\documentclass{aa}

\usepackage{graphicx}
\usepackage{txfonts}
\usepackage[colorlinks=true, linkcolor=blue, citecolor=blue, urlcolor=blue]{hyperref}
\usepackage{amsmath}    % Advanced maths commands
\usepackage{float} %To have a [H] option for the images
\usepackage{graphicx} %To import graphics
\usepackage{booktabs} %For nicer tables
\usepackage{hyperref} %To have hyperlinks in the bibliography
\usepackage{geometry}
\usepackage{ifthen}
\usepackage{lipsum}
\usepackage{color, soul} %To have \hl command
\usepackage{makecell}
\usepackage{subcaption}
\usepackage{xspace} % To have space after \nbody
\usepackage{multirow}
\usepackage{tablefootnote}
\usepackage{textgreek} % For \textomega

\usepackage[normalem]{ulem}
\usepackage[dvipsnames]{xcolor}

\newcommand{\lr}[1]{\left(#1\right)}

\newcommand{\BH}{{BH}}

\newcommand{\nbody}{\texorpdfstring{$N$-body\xspace}{N-body\xspace}}

\newcommand{\units}[1]{\,\mathrm{#1}}

\newcommand{\feh}{\mathrm{[Fe/H]}}
\newcommand{\mh}{\mathrm{[M/H]}}

\newcommand{\msun}{{\rm M}_\odot}

\newcommand{\sevn}{\textsc{sevn}\xspace}
\newcommand{\petar}{\textsc{petar}\xspace}
\newcommand{\parsec}{\textsc{parsec}\xspace}
\newcommand{\gaiamock}{\textsc{gaiamock}\xspace}
\newcommand{\bse}{\textsc{bse}\xspace}

\def\subinrm#1{\sb{\rm#1}}
    {\catcode`\_=13 \global\let_=\subinrm}
\mathcode`\_="8000
\def\upsubscripts{\catcode`\_=12 } 

\upsubscripts

\begin{document}

% \title{Isolated or dynamical: The origin of the dormant star-black hole binaries in \textit{Gaia} DR4}
% \titlerunning{Isolated or dynamical: The origin of the dormant star-black hole binaries in \textit{Gaia} DR4} 

\title{Evidence of cluster-dynamical effects in the \\formation of \textit{Gaia} DR4 black holes}
\titlerunning{Evidence of cluster-dynamical effects in the formation of \textit{Gaia} DR4 black holes}
% \titlerunning{Cluster-dynamical effects in \textit{Gaia} DR4 BHs}

% Alternative: BBH-BBH interactions in star clusters

% \subtitle{I. Overviewing the $\kappa$-mechanism}

\author{Daniel Marín Pina
\inst{1}
\and
Stefano Rinaldi
\inst{1}
\and
Michela Mapelli
\inst{1,2,3}
\and
Christian Burt
\inst{1}
\and
Víctor López Oller
\inst{1,4}
}

\institute{Universit\"at Heidelberg, Zentrum f\"ur Astronomie (ZAH), Institut f\"ur Theoretische Astrophysik, Albert-Ueberle-Str. 2, 69120,\\ $^{\,}$ Heidelberg, Germany\\    \email{daniel.marin@uni-heidelberg.de}
\and
Physics and Astronomy Department Galileo Galilei, University of Padova, Vicolo dell'Osservatorio 3, I--35122, Padova, Italy
\and
INAF - Osservatorio Astronomico di Padova, Vicolo dell’Osservatorio 5, I-35122, Padova, Italy
\and
Instituto de F\'isica Te\'orica (IFT) UAM-CSIC, C/ Nicol\'as Cabrera 13-15, Campus de Cantoblanco UAM, 28049 Madrid, Spain
}

\date{Received XX; accepted XX}

\abstract{The {\it Gaia} Data Release 4 (DR4) contains 26 candidate dormant black holes (BHs) in detached binaries with luminous companions, the first sample large enough for population studies. Their formation channel, isolated binaries or star clusters, remains a key open question. Here, we present a Bayesian inference study comparing their orbital periods, eccentricities, and mass ratios with two synthetic populations of detectable dormant BHs: one formed in low-mass young star clusters, simulated with the $N$-body code \petar coupled with \sevn, and one formed through isolated binary evolution, simulated with \sevn under the same assumptions. With this approach, we aim to quantify how many dormant BHs formed dynamically in clusters. Our simulations indicate that $71_{-16}^{+11}\%$ of all dormant BHs form in clusters, but, as they are harder to detect, they make up only $43_{-16}^{+16}\%$ of the detected sample. The combined model is strongly preferred over purely isolated ($\ln\mathcal{B}=5.1$) and purely dynamical ($\ln\mathcal{B}=8.4$) models. If $\sim16\%$ of stars form in low-mass bound clusters, clusters are $\sim4$ times more efficient per unit stellar mass than the field at forming detectable {\it Gaia} BHs. We classify eight systems, including {\it Gaia} BH1 and BH3, as likely to originate from clusters and ten as isolated, while six remain undetermined. Eccentricity is the main discriminant: all cluster-originated systems have $e \geq 0.43$, while most isolated ones have $e\leq0.21$. Using a weakly modelled inference method, we estimate the lower edge of the pair-instability mass gap to be at $\sim43.7^{+7.1}_{-6.3}\,$M$_\odot$, consistent with gravitational-wave constraints. Our simulations indicate that, under state-of-the-art assumptions for natal kicks and binary evolution, both isolated binary evolution and cluster dynamics play a role in the evolution of dormant BHs.}


\maketitle
%
%________________________________________________________________

\section{Introduction}

Dormant black holes (BHs) are X-ray-quiet binaries composed of a BH and a companion star. They offer a complementary view on BHs compared to X-ray-loud systems \citep{CorralSantana2015} and binary BH (BBH) mergers, which are only visible to current ground-based gravitational-wave (GW) observatories as they merge \citep[][]{TheLIGOScientificCollaboration2025}. Moreover, we expect that dormant BHs constitute a larger percentage of the population of BHs in binaries,  since they include systems with long orbital periods and \textit{normal} (i.e., non degenerate) stellar companions \citep{Rodriguez2024}.

% Dormant black holes (BHs) are X-ray-quiet binaries composed of a BH and a companion star. As opposed to X-ray binaries \citep{CorralSantana2015}, which are compact enough ($P\lesssim 10\units{d}$) for the BH to accrete mass from the companion star at a significant rate; or binary BH (BBH) mergers, which are only visible to current ground-based gravitational-wave (GW) observatories as they merge \citep[][]{TheLIGOScientificCollaboration2025}, dormant BHs constitute a view of the general population of BHs in binaries that is not limited to very short periods or coalescences. As such, we expect that dormant BHs might constitute a larger fraction of the population of BHs in binaries \citep{Rodriguez2024}.

The recently-published \textit{Gaia} Data Release 4 (DR4) contains 26 candidate dormant BHs \citep{GaiaBHsDR4}. This represents an order-of-magnitude increase over the two dormant BHs found in DR3 \citep[\textit{Gaia} BH1 and BH2,][]{elbadry_bh1, Chakrabarti2023, el-badry_bh2} and the dormant BH found in pre-release DR4 astrometry \citep[\textit{Gaia} BH3,][]{GaiaBH3}. Before \textit{Gaia}, only a few such systems had been found, mostly from radial-velocity surveys of star clusters and massive binaries \citep{Giesers2018, Giesers2019, Shenar2022, Mahy2022}. DR4 provides the first sample of dormant BHs large enough to statistically study the population. 

The orbits of these systems are difficult to explain with isolated binary evolution under state-of-the-art assumptions. The BH progenitor expands to become a supergiant with a radius larger than the present-day semimajor axis, so the binary should have gone through a common-envelope phase resulting in an orbit far tighter than observed \citep{elbadry_bh1, el-badry_bh2}. Reproducing \textit{Gaia} BH1 and BH2 in isolation requires either a common envelope with high ejection efficiencies \citep{elbadry_bh1} or highly non-conservative stable mass transfer \citep{Olejak2026, Mapelli2026}. A \textit{Gaia} BH3-like binary may form in isolation if its progenitor never expanded to a red supergiant \citep{ElBadry2024, Iorio2024}.

% and hierarchical triples provide an additional channel \citep{Generozov2024, Li2026}. 

Alternatively, dormant BHs can be dynamically formed in (and then ejected from) star clusters, where a BH can acquire a stellar companion via exchanges and three-body encounters. $N$-body simulations of young and open star clusters find that, per unit stellar mass, this channel forms \textit{Gaia} BH-like systems orders of magnitude more efficiently than isolated binary evolution \citep{DiCarlo2024, Rastello2023, Tanikawa2024}, although \cite{Kotko2024} find comparable rates for the two channels. \cite{DiCarlo2024} estimate that, even if only $10\%$ of stars form in clusters, dynamical binaries make up $\sim 80\%$ of the Galactic dormant BH population. \textit{Gaia} BH3 belongs to the ED-2 stream, which formed from a dissolved globular cluster \citep{Balbinot2024}, and dynamical models of this cluster show that \textit{Gaia} BH3 most likely formed through exchanges and repeated strong encounters \citep{MarinPina2024, MarinPina2025, MarinPina2026a}. Current predictions bracket the DR3 sample: with a realistic \textit{Gaia} selection function, the isolated binary-evolution models of \cite{Chawla2022} predict no detections in DR3, while the cluster models of \cite{DiCarlo2024} overpredict the number of detections by a factor of $\sim 8$ \citep{Nagarajan2025}. With only two BHs in DR3, the relative contribution of the two channels remains unconstrained.

% Here, we use population synthesis of dormant BHs formed in low-mass clusters and in isolation in the Galactic field to unravel the origin of the \textit{Gaia} BHs in DR4, identifying whether their properties show signs of a cluster-dynamical origin. 

Here, we use $N$-body simulations of dormant BHs born in low-mass clusters and population synthesis calculations of binary systems formed in isolation in the Galactic field to unravel the origin of the \textit{Gaia} BHs in DR4, identifying whether their properties show signs of having been formed in a cluster.

\section{Methods}
\label{sec:methods}

\subsection{Population synthesis}
\label{sec:popsynth}
For the cluster-originated sample, we use the catalogue of dormant BHs formed in the low-mass young open cluster simulations presented in \cite{MarinPina2026b}. These were modelled with the \nbody code \petar \citep{Wang2020}, which was coupled to the binary population synthesis code \sevn \citep{SperaMapelli2017, Spera2019, Mapelli2020, Iorio2023} for the first time. For our isolated sample, we use \sevn alone to simulate binaries in isolation, with the same initial conditions and evolutionary assumptions as the primordial binaries in the cluster models, so that all differences are only due to the effect of cluster dynamics. Here, we describe the setup of the simulations, but we refer the reader to \cite{MarinPina2026b} for a detailed explanation.

\subsubsection{\petar}
The cluster simulations of \cite{MarinPina2026b} follow the dynamics with \petar \citep{Wang2020}, a high-performance $N$-body code designed for dense, collisional star clusters. \petar splits gravitational interactions into long- and short-range. Long-range forces are computed with a Barnes--Hut tree \citep{BarnesHut1986} and advanced with a second-order leapfrog integrator. Close encounters are followed with a fourth-order Hermite integrator combined with slow-down algorithmic regularisation \citep[][]{SDAR}. This hybrid scheme makes it possible to simulate star clusters with a significant binary population.

\subsubsection{\sevn}
We use \sevn \citep{SperaMapelli2017, Spera2019, Mapelli2020, Iorio2023} to simulate stellar and binary evolution, both as part of the cluster simulations of \cite{MarinPina2026b} and to generate our isolated sample. \sevn is a population synthesis code that evolves single and binary stars by interpolating tables of pre-computed stellar evolution tracks.  We adopt the \parsec tracks, which extend down to $0.7\units{\msun}$ \citep{Bressan2012, Costa2025, Nguyen2025}. These produce a markedly different BH mass function compared to \bse \citep{Hurley2002}, even when both use the same core-collapse supernova prescription \citep[see][for a detailed comparison]{Iorio2023}.

For stars between $0.1\units{\msun}$ and $0.7\units{\msun}$, we instead use simple scaling relations between mass and luminosity, and between mass and radius, for main-sequence stars. Because the lifetime of these stars exceeds a Hubble time, we keep their properties fixed throughout the simulation. If one of them accretes enough mass to exceed $0.7\units{\msun}$, \sevn follows the rest of its evolution by interpolating the \parsec tracks. We refer the reader to \cite{Iorio2023} for a detailed description of \sevn.

\subsubsection{Initial conditions}
We obtain the sample of cluster-origin dormant BHs from the low-mass cluster simulations of \cite{MarinPina2026b}. This catalogue spans initial masses, $M_0$, between $300\units{\msun}$ and $4800\units{\msun}$, doubling $M_0$ in each step. Each set of initial conditions is realised over multiple Monte Carlo samples to average out random fluctuations. Stellar positions and velocities are generated with \textsc{McLuster} \citep{Kupper2011}, and initial binary properties with \textsc{RaccoonBinator} \citep{Torniamenti2021, Mestichelli2026b}. Lower-mass clusters receive more realisations, so that the total simulated stellar mass is the same for every $M_0$. This corresponds to a cluster initial mass function (CIMF) scaling as $M_0^{-2}$ \citep{PortegiesZwart2010}. The initial half-mass radius, $r_h$, follows the relation of \cite{MarksKroupa2012},
\begin{equation}
    \frac{r_h}{1\units{pc}} = 0.1 \lr{\frac{M_0}{1\units{\msun}}}^{0.13}.
\end{equation}
All clusters are initialised from a \cite{King1966} profile with concentration parameter $W_0=7$, with stellar masses drawn from a \cite{Kroupa2001} initial mass function (IMF) between $0.1\units{\msun}$ and $150\units{\msun}$. Each cluster is placed on a circular, Sun-like orbit at a Galactocentric radius of $r_g=8\units{kpc}$ in the \textsc{MWPotential2014} Milky Way potential of \cite{galpy}.

Binaries are built by pairing stars drawn from the IMF, with the mass-dependent binary fraction of \cite{Moe2017}; higher-order multiples are not included. The pairing, as well as the initial orbital period and eccentricity, depend on the primary mass, $m$, and we distinguish three regimes.

For massive primaries, $m \geq 15\units{\msun}$, mass ratios follow the \cite{Sana2012} distribution, $f(q)\propto q^{-0.1}$ with $0.01\leq q\leq 1$. Periods and eccentricities are drawn from \cite{Sana2012, Moe2017} as $f(P)\propto (\log P)^{-0.55}$ and $f(e)\propto e^{-0.42}$, within $10^{0.15}\leq P/(1\units{d})\leq 10^{5.5}$ and $0\leq e \leq 1-[P/(2\units{d})]^{-2/3}$. We use the same initial orbital period and initial eccentricity distribution for both isolated binaries and primordial binaries in star clusters.

For intermediate-mass primaries, $2<m/(1\units{\msun})<15$, the orbital parameters come from \cite{Kouwenhoven2007}: mass ratios follow $f(q)\propto q^{-0.4}$ with $0.1\leq q\leq 1$, eccentricities are thermal, $f(e)\propto e$, and periods follow Öpik's law, $f(P)\propto P^{-1}$.

For low-mass primaries, $m\leq 2\units{\msun}$, we set the binary fraction to $20\%$ and draw the orbital parameters following \cite{Raghavan2010}. Mass ratios are uniform in $0.01\leq q\leq 1$ and eccentricities are uniform, while $\log P$ follows a Gaussian centred on $\log P/(1\units{d})=5.03$ with a standard deviation of $2.28$, truncated to $0.1<\log P/(1\units{d})<10$. The resulting overall binary fraction is $\simeq 23\%$ and does not depend on $M_0$.

For the isolated-origin dormant BHs, we follow the binary setup as for the cluster-origin sample, albeit with some tweaks for computational efficiency. We sample primaries above $15\units{\msun}$, and only use the high-mass pairing. This is because, bar any interactions, only binaries with a sufficiently massive primary can form dormant BHs. 

\subsubsection{Stellar/binary evolution model parameters}
Here, we describe the most relevant assumptions, i.e., compact remnant masses, natal kicks and Roche-lobe overflow, that went into the \sevn input.

For compact remnant masses, we follow the rapid supernova (SN) model of \cite{Fryer2012}. As for natal kicks, we draw them at random from the log-normal distribution recently derived by \cite{Disberg2025} for young Galactic pulsars, then we modulate it by the fallback fraction, computed following \cite{Fryer2012}. \cite{MarinPina2026b} also included models where the kick was unmodulated by fallback, i.e. they are sampled directly from the distribution by \cite{Disberg2025}. However, those models result in a small sample of dormant BHs, which is affected by large stochastic fluctuations. We defer the study of strong natal kicks to a follow-up paper.

During Roche-lobe overflow, we assume that non-degenerate companions accrete none of the transferred mass \citep[accretion efficiency $f_a=0$,][]{Hurley2002, Iorio2023}. The mass leaving the system carries away angular momentum, which we model as an isotropic wind launched from the donor's surface \citep[the Jeans mode, after][]{Jeans1924, Jeans1925}. Non-conservative mass transfer with Jeans-mode angular-momentum loss is appropriate when the accretor is much less massive than the donor, such as for \textit{Gaia} BH progenitors \citep{Olejak2026,Mapelli2026}.

We consider two values for the initial metallicity: $Z=Z_\odot$ (where $Z_\odot=0.014$, \citealt{Asplund2009}), comparable to \textit{Gaia} BH1 and BH2, and $Z=0.01 Z_\odot$, comparable to \textit{Gaia} BH3. In the DR4 catalogue, the metallicity is reported as $\mh$ instead of $\feh$; these values are only equal for a solar-scaled abundance pattern, i.e., when [$\alpha$/Fe$] = 0$. For $\alpha$-enhanced stars, which are typical of metal-poor and old populations, $\mh$ is slightly higher than $\feh$. Accounting for the choice of a single natal kick model, two metallicities and five initial cluster masses lead to 10 distinct sets of initial conditions for the cluster simulation catalogue. Since we run several random realisations of each set to average out stochastic effects, our sample of cluster-origin dormant BHs is obtained from 992 cluster simulations. For the isolated-origin sample, we generate $10^6$ dormant BH progenitors. For both the isolated binaries and cluster simulations, we evolve them for $1\units{Gyr}$, with a snapshot saved every $1\units{Myr}$. For a parameter-space exploration of isolated dormant BHs we refer to the companion paper by Mapelli et al. (in prep).

\subsubsection{Dormant BH sample selection}
Here, we explain how we extract the sample of BH--star binaries from the simulations. For our cluster-origin sample, \petar finds them with a KDTree nearest-neighbour search, as in e.g. \cite{Zheng2026}. We first keep every gravitationally bound pair made of a BH and a non-degenerate star. Unlike \cite{MarinPina2026b}, we do not apply a filter to exclude potentially X-ray bright sources because at least one \textit{Gaia} BH (BH10) can be associated with an X-ray source. Finally, because \petar does not include gravitational-wave (GW) recoil kicks, we discard dormant BHs whose BH formed in a BBH merger, assuming that such BHs would have been ejected from the cluster. For our isolated simulation, we include all non-degenerate star--BH binaries that have not been disrupted or merged.

\subsubsection{Detectability}
\label{ssec:gaiamock}

We estimate the probability that each simulated dormant BH would be detected as a \textit{Gaia} DR4 BH with \gaiamock \citep{gaiamock}, which forward-models the \textit{Gaia} epoch astrometry and the processing of astrometric binaries.

The mock astrometry is fitted with a simplified version of the cascade of astrometric models used in DR3. Sources are first fitted with a single-star solution. If its renormalised unit weight error exceeds $1.4$, \gaiamock tries acceleration solutions and, if these are rejected, a Keplerian orbital solution. We count a source as detected if it receives an orbital solution that passes the quality cuts applied to the astrometric orbits published in DR3. The mock catalogue produced in this way is equivalent to the DR3 catalogue of astrometric orbits, but with a DR4 observing baseline. Since \gaiamock assumes the same epoch uncertainties and quality cuts as in DR3, these probabilities are likely conservative. 

As a caveat, \gaiamock only models the detection of an astrometric orbit. This correlates, but is not exactly equal to, the vetting procedure for dormant BHs in DR4. In particular, \gaiamock does not predict the detection of spectroscopic binaries such as \textit{Gaia} BH4.

For each simulated dormant BH, we compute the absolute $G$ magnitude of the companion from its luminosity and effective temperature, using the bolometric corrections of \citet{Flower1996}, as revised by \citet{Torres2010}, and the colour transformations of \citet{Jordi2010}. We then simulate random realisations of the binary, drawing its position from an exponential Galactic disc with a scale height of $300\units{pc}$ and a scale length of $2.5\units{kpc}$, within $3\units{kpc}$ of the Sun, and drawing its orbital phase and orientation at random, with isotropic inclinations. The detection probability, $w_i$, is the fraction of realisations that are detected. We use 100 realisations for each cluster system and a single one for each isolated system, for which $w_i$ is therefore either 0 or 1. Since every binary appears in many snapshots, the mean of $w_i$ over a population is still an unbiased estimate of its detection probability.

We construct our simulated samples with two initial metallicities: high, $Z=Z_\odot$ (where $Z_\odot=0.014$, \citealt{Asplund2009}), and low, $Z=0.01 Z_\odot$. Within our distance limit ($\leq 3\units{kpc}$), there are more high-metallicity than low-metallicity stars. In order to account for this, we reweigh the visibility by their relative abundances. Similarly to \cite{MarinPina2026b}, we take the number of high- and low-metallicity stars in the DR3 catalogue \citep{Gaia2023}. We find $N_{Z_\odot}=76\,192\,762$ high-metallicity stars ($-0.5\leq\feh\leq0.5$) and $N_{0.01Z_\odot}=49\,892\,006$ low-metallicity stars ($-2.5\leq\feh\leq-1.5$). We multiply each $w_i$ by $N_{Z_i} / \langle N_Z \rangle$, where $Z_i$ is the metallicity of system $i$ and $\langle N_Z \rangle$ is the mean of $N_{Z_i}$ over the simulated sample. Since this reweigh is normalised, $\langle w\rangle$ keeps its meaning as the fraction of detected systems for each simulated population.

We show the simulated sample of cluster- and isolated-origin dormant BHs, weighted by their visibility, in Figures~\ref{fig:corner:cl} and~\ref{fig:corner:iso}, respectively.

\subsection{Mixing fraction inference}

Here, we use Bayesian methods with the population synthesis simulations from Sect.~\ref{sec:popsynth} to infer the mixing fraction of the cluster-origin population, $\theta$. The procedure that we outline here follows the approach of \cite{Mandel2019}. First, we parametrise each dormant BH with the vector $\Vec{d} = \left(\log_{10}(P/1\,\mathrm{d}),\ e,\ q\right)$, where $P$ is the orbital period, $e$ the eccentricity, and $q=m_\star/m_{BH}$ the mass ratio. We exclude BH21 from our analysis, because its luminous companion is a white dwarf, whereas our simulated samples only contain BHs with non-degenerate companions. We model the observed sample $\{\Vec{d}_j\}_{j=1}^{N}$ as a mixture of
two populations, cluster- and isolated-origin. Each dormant BH, detected or not, belongs to the cluster population with probability $\theta$ and to the isolated population with probability $1-\theta$, independently of the other objects. As such, $\theta$ represents the \textit{intrinsic} fraction of cluster-origin dormant BHs. The likelihood is
\begin{equation}
  \mathcal{L}(\Vec{d} \mid \theta) = \prod_{j=1}^{N} \frac{\theta\,  p_C(\Vec{d}_j) + (1-\theta)\, p_I(\Vec{d}_j)}{\alpha(\theta)},
  \label{eq:likelihood}
\end{equation}
where 
\begin{equation}
  \alpha(\theta) = \theta\, \langle w_C \rangle + (1-\theta)\, \langle w_I \rangle
  \label{eq:alpha_simple}
\end{equation}
is the fraction of all dormant BHs that \textit{Gaia} detects, and $w_i \in [0, 1]$ is the probability that a simulated system is detected in DR4, computed as in Sect.~\ref{ssec:gaiamock}; $\langle w_C \rangle$ and $\langle w_I \rangle$ are its means over each population. The densities $p_C$ and $p_I$ are Gaussian kernel density estimates (KDEs) of the simulated systems of each population, with the bandwidth set by Silverman's rule \citep{Silverman1986}, and convolved with the measurement uncertainties of each \textit{Gaia} BH. To compute the convolution, we draw samples of $P$, $e$ and the component masses of each \textit{Gaia} BH from its reported uncertainties. For efficiency, we fit them with a Gaussian mixture model, so that the convolution with the Gaussian KDE is analytic.

We adopt a uniform prior, $\pi(\theta) = 1$ for $0 \le \theta \le 1$. We do not take the total predicted rates into account in our Bayesian estimate as the systematic uncertainties are too large. The posterior is
\begin{equation}
  p(\theta \mid \Vec{d}) = \frac{\mathcal{L}(\Vec{d} \mid \theta)\, \pi(\theta)}{\mathcal{Z}},
  \qquad
  \mathcal{Z} = \int_0^1 \mathcal{L}(\Vec{d} \mid\theta)\, \pi(\theta)\, {\rm d}\theta,
  \label{eq:posterior}
\end{equation}
where the normalisation $\mathcal{Z}$ is the Bayesian evidence.

% We account for the finite size of the simulated samples by bootstrapping the computation of the posterior. We resample the simulated binaries of each population with replacement, rebuild both KDEs, and recompute the posterior of $\theta$ and $P(C \mid \Vec{d}_j)$. Because the same binary appears in many snapshots, we resample whole binaries rather than individual snapshots. We repeat this procedure 50 times, recomputing $\langle w_C \rangle$ and $\langle w_I \rangle$ in each resample.

Besides the intrinsic fraction, we report the cluster fraction among detected systems, $\theta_{\rm det} = \theta \, \langle w_C \rangle/\alpha(\theta)$, which is the quantity directly comparable to the DR4 sample. 

To test whether the data require two populations, we compare the mixture model with two single-population models: cluster-origin only ($\theta = 1$) and isolated-origin only ($\theta = 0$). These models have no free parameters, so their evidences are $\mathcal{Z}_{\rm C} = \mathcal{L}(1)$ and $\mathcal{Z}_{\rm I} = \mathcal{L}(0)$. We compute the Bayes factors $\mathcal{B}_{\rm mix,C} = \mathcal{Z} / \mathcal{Z}_{\rm C}$ and $\mathcal{B}_{\rm mix,I} = \mathcal{Z} / \mathcal{Z}_{\rm I}$. We interpret $\ln \mathcal{B}$ following \citet{KassRaftery1995}: values above 1, 3 and 5 indicate positive, strong and very strong evidence for the mixture model, and the corresponding negative values indicate evidence for the single-population model. Since we assume equal prior probabilities for the models, the Bayes factor equals the posterior odds ratio. 

\subsection{Classification of individual \textit{Gaia} BHs}
\label{sec:classification}

Here, we use the mixture model to compute the probability that each \textit{Gaia} BH belongs to the cluster population. For a given $\theta$, this probability is
\begin{equation}
  P(\mathrm{C} \mid \Vec{d}_j, \theta) = \frac{\theta\, p_C(\Vec{d}_j)}{\theta\, p_C(\Vec{d}_j) + (1-\theta)\, p_I(\Vec{d}_j)}.
  \label{eq:pc_theta}
\end{equation}
We marginalise over the posterior of $\theta$ (Eq.~\ref{eq:posterior}) to obtain
\begin{equation}
  P(C \mid \Vec{d}_j) = \int_0^1 P(C \mid \Vec{d}_j, \theta)\, p(\theta \mid \Vec{d})\, {\rm d}\theta,
  \label{eq:pc}
\end{equation}
and $P(I \mid \Vec{d}_j) = 1 - P(C \mid \Vec{d}_j)$. We classify a \textit{Gaia} BH as cluster-origin if the 16th percentile of $P(C \mid \Vec{d}_j)$ over the posterior of $\theta$ is above $0.5$, as isolated-origin if the 84th percentile is below $0.5$, and as undetermined otherwise. 

\textit{Gaia} BHs with no detectable simulated system of either population within $|\Delta \log_{10}(P/1\,{\rm d})| < 0.3$, $|\Delta e| < 0.15$ and $q$ within $30\%$ of their observed values are flagged as unsupported systems and excluded from the inference of $\theta$, but we still report their $P(C \mid \Vec{d}_j)$.

\section{Results}

\subsection{Population-wide results}
\begin{figure}
    \resizebox{\hsize}{!}{\includegraphics{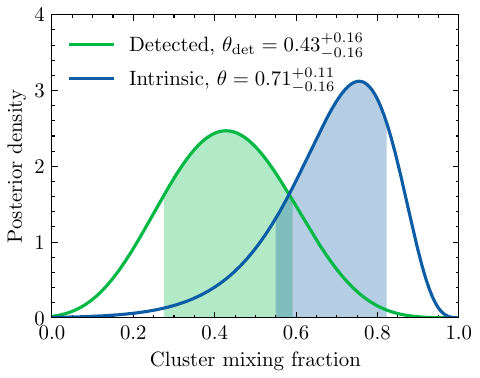}}
    \caption{Posterior distributions for the intrinsic fraction of cluster-origin dormant BHs, $\theta$ (blue), and for the fraction of cluster-origin BHs among the detected \textit{Gaia} BHs, $\theta_{\rm det}$ (green). A value of $\theta=1$ means that all dormant BHs formed in clusters, whereas $\theta=0$ means they all form in isolated binaries in the field; same for $\theta_{det}$ for the dormant BHs in DR4. The shaded regions mark the $68\%$ credible intervals.}
    \label{fig:posterior}
\end{figure}

Figure~\ref{fig:posterior} shows the posterior for the mixing fraction $\theta$. We find an intrinsic cluster fraction $\theta = 0.71_{-0.16}^{+0.11}$, where the central value is the median and the uncertainties represent the $68\%$ credible interval of the posterior. Cluster-origin dormant BHs are less likely to be detected than isolated ones ($\langle w_C \rangle / \langle w_I \rangle \simeq 0.31$), so they make up a smaller fraction of the detected sample, $\theta_{\rm det} = 0.43_{-0.16}^{+0.16}$. BH4, which has no support in our simulations (Sect.~\ref{sec:classification}), is excluded from the fit.

Bayesian inference prefers a model where the majority of dormant BHs formed in clusters. As a further test, we compare the mixture model (cluster + isolation) with a model in which all \textit{Gaia} BHs form through isolated binary evolution ($\theta = 0$). We find $\ln \mathcal{B}_{\rm mix,I} = 5.1$, strongly in favour of a model where a significant fraction of \textit{Gaia} BHs formed in cluster environments. The mixture model is also very strongly preferred over a model in which all \textit{Gaia} BHs formed in clusters ($\theta = 1$), with $\ln \mathcal{B}_{\rm mix,C} = 8.4$, so the data require both formation channels, even after penalising for the extra parameter.

This result agrees with previous studies suggesting that low-mass star clusters form \textit{Gaia} BHs more efficiently than isolated binary evolution. In \cite{Nagarajan2025}, the authors find that the isolated models of \cite{Chawla2022} predict no detections in DR3, whereas the dynamical models of \cite{DiCarlo2024} overpredict them by a factor of $\sim 8$. While both predictions are likely to suffer from systematic uncertainties, this discrepancy already hints towards dynamics being a more efficient formation channel.

However, not all stars form in clusters. According to the models of \cite{Anders2021}, about $16\%$ of stars formed in low-mass bound clusters. Taking this fraction at face value, our inferred value of $\theta_{\rm det}$ implies that clusters are $\sim 4$ times more efficient than the Galactic field at forming detectable \textit{Gaia} BHs, and the intrinsic fraction $\theta$ implies that they are $\sim 13$ times more efficient at forming dormant BHs. In clusters, only a small fraction of dormant BHs form through the (possibly perturbed) evolution of a primordial binary: primordial binaries contribute only $\sim 6\%$ of all dormant BHs  
\citep{MarinPina2026b, DiCarlo2024}, and the rest form through dynamical interactions. \cite{MarinPina2026b} find that $\sim 73\%$ of the dormant BHs in clusters form from the exchange of a star and/or BH into a binary (exchange channel), while $\sim 21\%$ form from a previously-unbound star and BH (three-body channel). 

\subsection{Individual \textit{Gaia} BH predictions}

\begin{figure}
    \resizebox{\hsize}{!}{\includegraphics{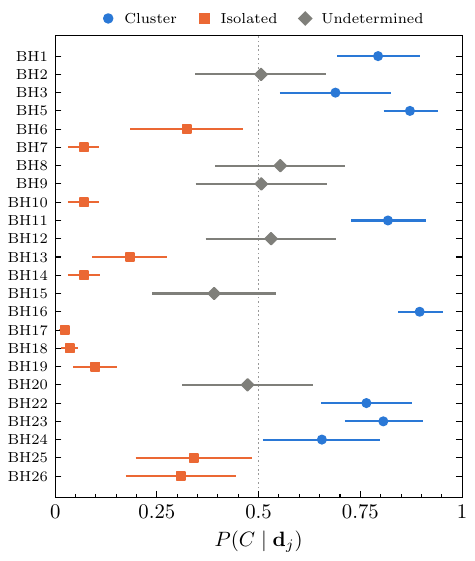}}
    \caption{Origin of the \textit{Gaia} BHs in DR4. Each point represents the probability $P(C \mid \Vec{d}_j)$ that a given \textit{Gaia} BH formed in a star cluster. The error bars show the 16th to 84th percentile range of $P(C \mid \Vec{d}_j, \theta)$ over the posterior of $\theta$. Symbols and colours show the classification (Sect.~\ref{sec:classification}): cluster origin (blue circles), isolated origin (orange squares), and undetermined (grey diamonds).}
    \label{fig:pc}
\end{figure}

Figure~\ref{fig:pc} shows the probability that each \textit{Gaia} BH formed in a cluster, $P(C \mid \Vec{d}_j)$, together with its classification (Sect.~\ref{sec:classification}). Of the 26 \textit{Gaia} BHs, we classify eight as cluster-origin (BH1, BH3, BH5, BH11, BH16, BH22, BH23, and BH24) and ten as isolated-origin (BH6, BH7, BH10, BH13, BH14, BH17, BH18, BH19, BH25, and BH26), while six remain undetermined (BH2, BH8, BH9, BH12, BH15, and BH20). BH4 has no support in our simulations: its period of $1.9\units{d}$ is shorter than the shortest period allowed in \gaiamock (Sect.~\ref{ssec:gaiamock}). We exclude BH21 from the inference since the companion star is a white dwarf.

\begin{figure}
    \resizebox{\hsize}{!}{\includegraphics{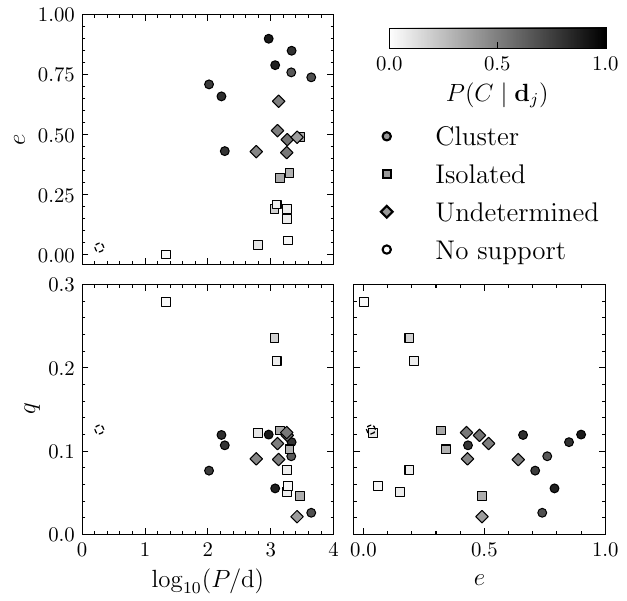}}
    \caption{Properties of \textit{Gaia} BHs in DR4 and their origin. Each point is a \textit{Gaia} BH, and we show their orbital period, $P$, eccentricity, $e$, and mass ratio, $q = m_\star/m_\BH$. The points are shaded by the probability of a cluster origin, $P(C \mid \Vec{d}_j)$, from white (isolated origin) to black (cluster origin). Marker shapes show the classification, as in Fig.~\ref{fig:pc}.}
    \label{fig:corner}
\end{figure}

Orbital eccentricity is the main property that determines this classification, as visible in  Fig.~\ref{fig:corner}. All eight cluster-origin systems have $e \geq 0.43$, whereas seven of the ten isolated-origin systems have $e \leq 0.21$; the remaining three, BH25, BH26 and BH6, have $e = 0.32$, $0.34$ and $0.49$. This is consistent with the population analysis of \cite{MarinPina2026b}, in which $\gtrsim 90\%$ of the detectable dormant BHs have $e > 0.1$. The six undetermined systems have $0.43 \leq e \leq 0.64$.

Among the three \textit{Gaia} BHs known before DR4, we classify \textit{Gaia} BH1 ($P(C \mid \Vec{d}_j) = 0.79$) as cluster-origin, in line with the difficulty of forming its wide orbit through common-envelope evolution \citep{elbadry_bh1} and with the dynamical formation of BH1-like systems in young star clusters \citep{Rastello2023, DiCarlo2024}. \textit{Gaia} BH2 ($P(C \mid \Vec{d}_j) = 0.51$) remains undetermined due to its larger period. \textit{Gaia} BH3 ($P(C \mid \Vec{d}_j) = 0.69$) is classified as cluster-origin, which agrees with its association with the ED-2 stream \citep{Balbinot2024, MarinPina2024}.

\section{Discussion}
\label{sec:discussion}

\subsection{Black hole masses}
\label{sec:bh_masses}
Both the isolated and cluster models predict larger $m_{BH}$ than what is seen in \textit{Gaia} DR4. Even in the models with $Z=Z_\odot$, the median detected BH mass is $m_{BH}\simeq 23\units{\msun}$ in the cluster models and $m_{BH}\simeq 21\units{\msun}$ in the isolated models (see Figures~\ref{fig:corner:cl} and~\ref{fig:corner:iso}), whereas for the \textit{Gaia} BHs in DR4, $m_{BH}\sim 9\units{\msun}$ (Fig.~\ref{fig:mBH}).

A similar issue was found by \cite{Whitaker2026}, who report the discovery of a dormant BH-star binary in the globular cluster \textomega~Centauri, with a BH mass of $m_{BH} = 4.46_{-1.01}^{+1.22}\units{\msun}$. They note that this is lower than the BH masses of $\sim (10 - 30)\units{\msun}$ in the cluster simulations by \cite{GonzalezPrieto2025}, and suggest that the initial BH mass distribution in these models may need to be revised. These results hint that cluster simulations may report a BH mass spectrum systematically biased towards large $m_{BH}$. %% Note that this is not a bias! This bias might be resolved by considering higher, neutron-star-like kicks for BHs \citep[see e.g., Fig.~2 in][]{Mapelli2026}.
A possible solution to this inconsistency is that the natal kicks of BHs do not follow the most commonly assumed distributions \citep[e.g.,][]{Fryer2012}, according to which BHs with mass $m_{\rm BH}\geq{}20$~M$_\odot$ receive very weak natal kicks. For instance, \cite{Mapelli2026} show that the mass function of dormant BHs with solar-metallicity companions peaks at $\sim{16-20}$~M$_\odot{}$ if weak natal kicks are assumed and at $\sim{8-9}$~M$_\odot{}$ if BH natal kicks are sampled from the same distribution as Galactic pulsars (see, e.g. Figs.~1--2 of \citealt{Mapelli2026}). We refer to the companion paper (Mapelli et al. 2026b) for further details.

\subsection{Pair-instability mass gap}
\begin{figure}
    \resizebox{\hsize}{!}{\includegraphics{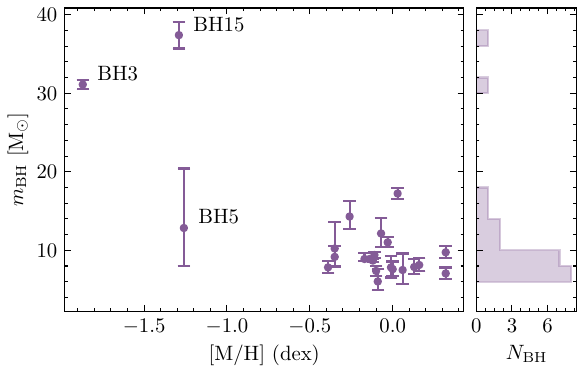}}
    \caption{Black hole mass -- metallicity relation. In the left panel, the mass of the BH, $m_{BH}$, as a function of the metallicity of the companion star, [M/H], for all \textit{Gaia} BHs with measured metallicity in DR4. In the right panel, a histogram of the black hole masses in DR4.}
    \label{fig:mBH}
\end{figure}

The DR4 dormant BH sample also provides a simple, weakly modelled constraint on the lower edge of the pair-instability mass gap at low metallicities, $m_{PI}$. The two most massive BHs in DR4 are those of BH15, $m_{BH15} = 37.4\units{\msun}$, and BH3, $m_{BH3} = 31.1\units{\msun}$, both with metal-poor companions (Fig.~\ref{fig:mBH}). We assume that (i) the masses of the detected BHs are independent draws from a distribution that is truncated at $m_{PI}$, (ii) this distribution is non-zero and approximately flat just below the truncation, and (iii) \textit{Gaia} can detect BHs with masses up to $m_{PI}$. Under these assumptions, the two largest \textit{Gaia}  BH masses constrain the truncation point. Using the estimator by \cite{RobsonWhitlock1964}, we find a median $m_{PI} = m_{BH15} + (m_{BH15} - m_{BH3})$, with a 68\% confidence interval given by
\begin{equation}
  m_{BH15} \leq m_{PI} \leq m_{BH15} + 2.1\, (m_{BH15} - m_{BH3}).
  \label{eq:robson_whitlock}
\end{equation}
This yields $m_{PI} = 43.7^{+7.1}_{-6.3}\units{\msun}$.

This estimate formally holds only if we can assume a near-uniform BH mass spectrum close to the lower edge of the pair-instability mass gap. If we instead assume that the BH mass function near the gap scales as $m^{-\alpha}$, the median estimate of the lower edge of the gap increases with $\alpha$, 
\begin{equation}
    m_{PI} = (2m^{1-\alpha}_{BH15} - m^{1-\alpha}_{BH3})^{1/(1-\alpha)}.
\end{equation}
For instance, a Salpeter-like slope \citep[$\alpha=2.35$,][]{Salpeter1955} gives $m_{PI} \simeq 47.8\units{\msun}$, which is within the 68\% interval derived above. The median is therefore only mildly sensitive to the assumed slope, while the dominant uncertainty is the small number of BHs. Selection effects change the shape of the observed mass distribution, but not its truncation point, given our assumption that \textit{Gaia} can detect BHs with masses close to $m_{PI}$.

Our estimate is consistent with the values inferred from gravitational-wave data, e.g., $m_{PI} = 44.3^{+5.9}_{-3.5}\units{\msun}$ \citep{Antonini2026} and $m_{PI} = 44^{+5}_{-4}\units{\msun}$ \citep{Tong2026}. Given that it relies on only two BHs, we regard it as a consistency check rather than as an independent constraint. Future \textit{Gaia} releases, possibly with more high-mass, metal-poor dormant BHs, will tighten it considerably.

\subsection{Caveats}
$N$-body simulations of star clusters are computationally expensive and the computing time scales approximately with $N^2$ \citep{Aarseth2003,Wang2020}. 
For this reason, we have limited our current analysis to star clusters in the mass range $300$--$4800\units{\msun}$ and we have only considered initial King profiles \citep{King1966}. In a follow-up work, we will extend our simulations to higher masses and we will investigate alternative initial density profiles, which might provide a more realistic representation of young low-mass clusters (e.g., fractal initial conditions \citealt{DiCarlo2024}). Furthermore, we have only considered two metallicities ($Z=Z_\odot{}$ and $0.01\,{}Z_\odot$), one model for BH natal kicks, and a single setup for stellar and binary evolution (e.g., only one value $\alpha{}_{\rm CE}=1$ for the common-envelope efficiency parameter). The companion paper by Mapelli et al. (in prep.) shows that BH natal kicks have a key impact on both dormant BH masses and orbital eccentricities, and the treatment of common-envelope phases significantly affects the orbital period distribution in the case of isolated-binary simulations. In light of the \textit{Gaia} DR4 data, in a follow-up work, we will include these different models in our analysis.

\section{Conclusions}
\label{sec:conclusions}

We have investigated whether the dormant BHs of \textit{Gaia} DR4 carry signatures of a dynamical origin in star clusters. Specifically, we have compared their orbital periods, eccentricities and mass ratios with two simulated populations of dormant BHs: one formed in low-mass young star clusters, modelled with the $N$-body code \petar coupled to \sevn, and one formed through isolated binary evolution, modelled with \sevn using the same initial binary properties and evolutionary assumptions. We have described the observed sample as a mixture of the two populations, inferred the intrinsic cluster-origin mixing fraction, $\theta$, accounting for the \textit{Gaia} DR4 selection function and the measurement uncertainties, and we have computed the probability that each \textit{Gaia} BH formed in a cluster. Our main results are the following.
\begin{itemize}
    \item According to our simulations, star clusters dominate the intrinsic population of dormant BHs, but not the detected one. We infer an intrinsic cluster fraction of $\theta = 0.71_{-0.16}^{+0.11}$. Because cluster-origin systems are less likely to be detected, they make up a fraction $\theta_{\rm det} = 0.43_{-0.16}^{+0.16}$ of the DR4 sample.
    \item The data require both formation channels. The mixture model is very strongly preferred over both a purely isolated population ($\ln \mathcal{B}_{\rm mix,I} \simeq 5.1$) and a purely dynamical population ($\ln \mathcal{B}_{\rm mix,C} \simeq 8.4$).
    \item If $\sim 16\%$ of stars form in low-mass bound clusters \citep{Anders2021}, clusters are, per unit stellar mass, $\sim 4$ times more efficient than the Galactic field in forming detectable \textit{Gaia} BHs, and $\sim 13$ times more efficient in forming dormant BHs.
    \item We classify eight of the 26 \textit{Gaia} BHs as cluster-origin and ten as isolated-origin, while six remain undetermined. We exclude BH21, whose luminous companion is a white dwarf, and BH4, whose short orbital period lies outside the region of the parameter space covered by our detectable simulated systems.
    \item The orbital eccentricity is the main discriminant between the two channels. All cluster-origin systems have $e \geq 0.43$, and seven of the ten isolated-origin systems have $e \leq 0.21$, because dynamical encounters leave most dormant BHs on eccentric orbits.
    \item From the previously-known \textit{Gaia} BHs, we find that BH1 and BH3 are most likely of cluster origin, while \textit{Gaia} BH2 remains undetermined. 
    \item Using a weakly modelled inference method, we derive an estimate of $m_{PI} \simeq 43.7^{+7.1}_{-6.3}\units{\msun}$ for the lower edge of the pair-instability mass gap, driven by the two most massive \textit{Gaia} BHs, BH15 and BH3. This rough estimate is consistent with gravitational-wave constraints \citep{Antonini2024, Antonini2026, Tong2026}.
\end{itemize}
Our results indicate that isolated binary evolution and cluster dynamics both play a role in shaping the population of dormant BHs revealed by \textit{Gaia}.

\begin{acknowledgements}
    DMP thanks Lucas de Sá for discussions on the pair-instability mass gap and the applicability of the statistics.
    
    % DFG grant and STRUCTURES
    DMP acknowledges support from the Deutsche Forschungsgemeinschaft (DFG, German Research Foundation) through project number 546850815 (acronym: DoBlack) and under Germany's Excellence Strategy EXC 2181/1 - 390900948 (the Heidelberg STRUCTURES Excellence Cluster). MM acknowledges support from the European Research Council for the ERC Advanced grant IMBLACK, under contract no. 101197608.
    SR acknowledges support from the Deut\-sche For\-schungs\-ge\-mein\-schaft (DFG, German Research Foundation) – project number 546677095.
    VLO acknowledges support from the Spanish National Research Council (CSIC) through a JAE-PRE predoctoral contract under the supervision of Sachiko Kuroyanagi. VLO also acknowledges institutional support from the Instituto de F\'isica Te\'orica (IFT UAM-CSIC) through its Severo Ochoa Centre of Excellence grant CEX2025-001574-S, funded by MICIU/AEI/10.13039/501100011033.
    
    % Helix
    The authors acknowledge support by the state of Baden-Württemberg through bwHPC and the German Research Foundation (DFG) through grant INST 35/1597-1 FUGG. 

    % SDS
    The authors gratefully acknowledge the data storage service SDS@hd supported by the Ministry of Science, Research and the Arts Baden-Württemberg (MWK) and the German Research Foundation (DFG) through grant INST 35/1803-1 FUGG and INST 35/1804-1 LAGG.
    
    % DFG grant (to be modified as you see fit with the exception of the number of the grant)
    % The authors acknowledge support from the Deutsche Forschungsgemeinschaft (DFG, German Research Foundation) through project number 546850815 (acronym: DoBlack).

    % STRUCTURES (as you used structures money for travel you should as well): 
    % The authors acknowledge support from the Deutsche Forschungsgemeinschaft (DFG, German Research Foundation) under Germany's Excellence Strategy EXC 2181/1 - 390900948 (the Heidelberg STRUCTURES Excellence Cluster).
\end{acknowledgements}

\bibliographystyle{aa} 
\bibliography{bibliography} 

\onecolumn
\begin{appendix}
\section{Corner plots}
\begin{figure*}[h]
    \sidecaption
    \includegraphics[width=12cm]{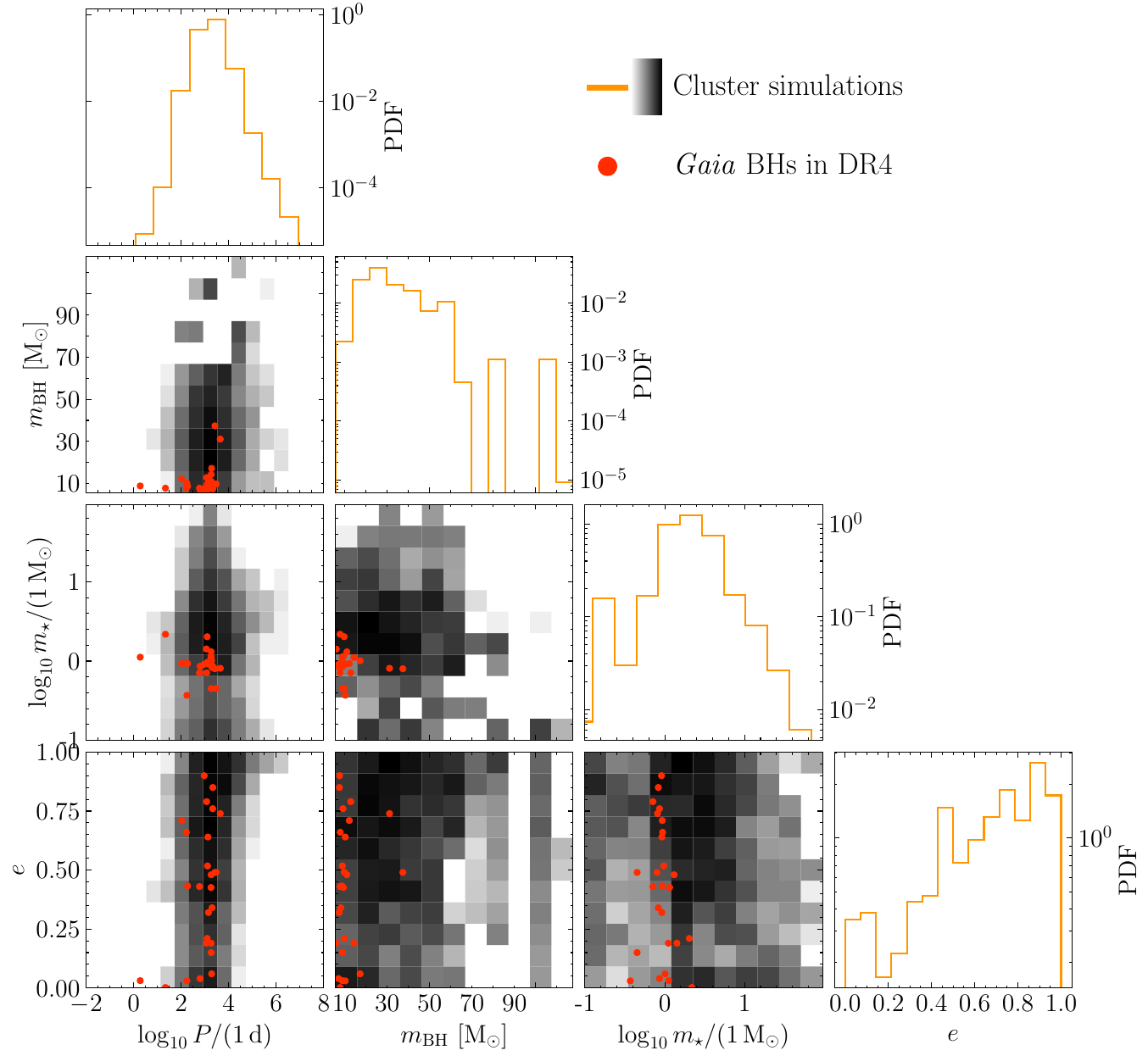}
    \caption{Properties of our cluster-origin sample. We show the probability density function of the orbital period ($P$), BH mass ($m_{BH}$), star mass ($m_\star$), and eccentricity ($e$), for the dormant BHs formed in the cluster models of \cite{MarinPina2026b}. The \textit{Gaia} BHs in DR4 are shown as red dots.}
    \label{fig:corner:cl}
\end{figure*}

\begin{figure*}[b]
    \sidecaption
    \includegraphics[width=12cm]{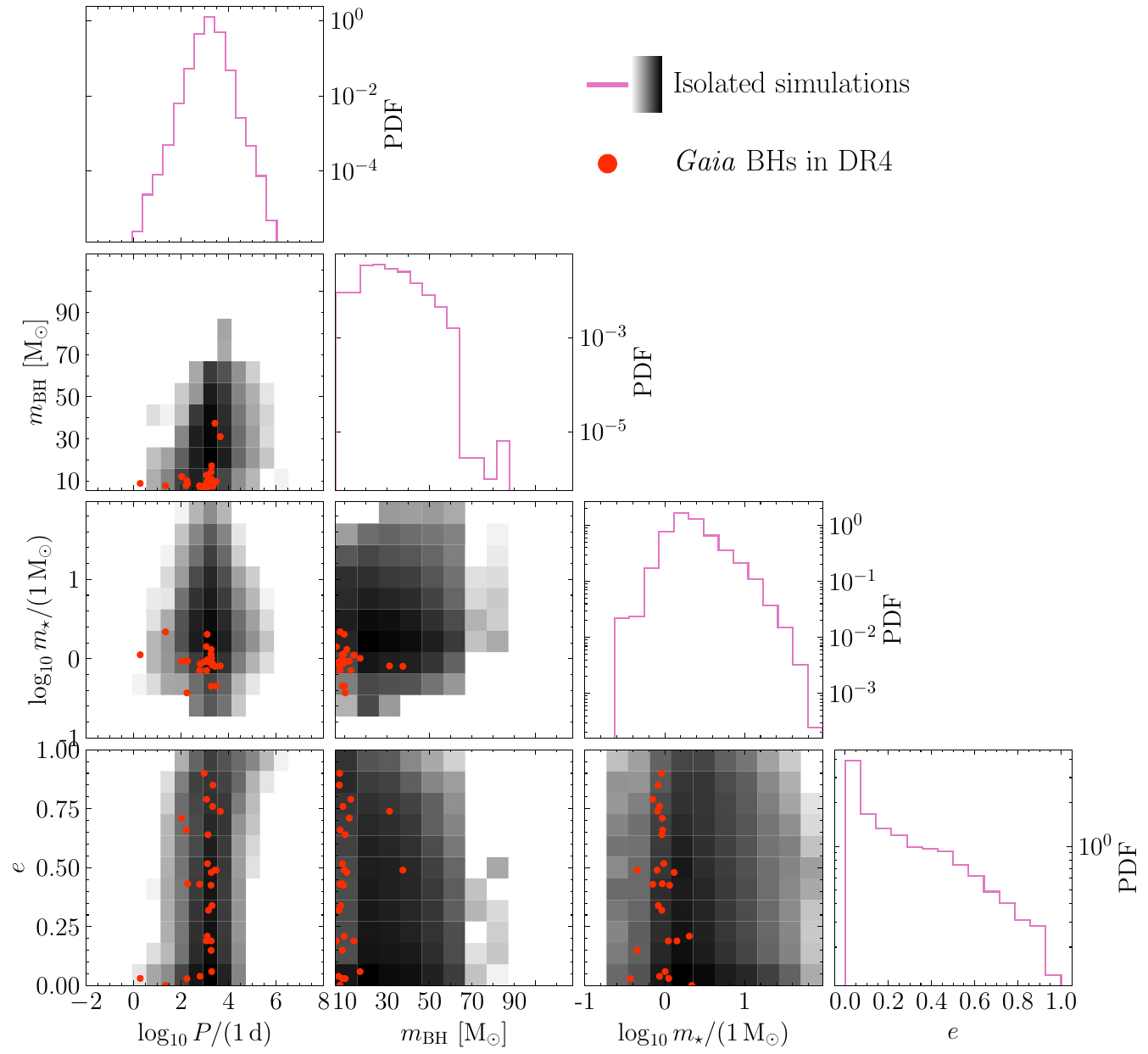}
    \caption{Properties of our isolated-origin sample. We show the probability density function of the orbital period ($P$), BH mass ($m_{BH}$), star mass ($m_\star$), and eccentricity ($e$), for the dormant BHs formed in our isolated-origin sample. The \textit{Gaia} BHs in DR4 are shown as red dots.}
    \label{fig:corner:iso}
\end{figure*}

In this Appendix, we report the corner plots of $\{\log P, m_\BH, \log m_\star, e\}$ for all the dormant BHs in our simulations, weighted by their visibility in DR4 (see Sect.~\ref{ssec:gaiamock}). Fig.~\ref{fig:corner:cl} shows the cluster-origin sample, and Fig.~\ref{fig:corner:iso} shows the isolated-origin sample. Overlaid to the simulations, we show the \textit{Gaia} BHs in DR4.

\end{appendix}

\end{document}